\documentclass[conference]{IEEEtran}
\IEEEoverridecommandlockouts
\usepackage[OT1]{fontenc}
\usepackage{cite}
\usepackage{amsmath,amssymb,amsfonts}
\usepackage{graphicx}
\usepackage{textcomp}
\usepackage{xcolor}
\usepackage{booktabs}
\usepackage{multirow}
\usepackage{url}
\usepackage{xspace}
\usepackage[hidelinks]{hyperref}  

\newcommand{\sysname}{DiVaST\xspace}
\newcommand{\sthree}{DiVaST-3L-768H\xspace}  

\begin{document}

\title{\sysname: Distilling a Small Transformer for\\ Joint Vulnerability and SATD Detection}

\author{\IEEEauthorblockN{Md Nafiu Rahman\textsuperscript{*}}
\IEEEauthorblockA{\textit{Brac University}\\
Dhaka, Bangladesh\\
nafiu.rahman@bracu.ac.bd}
\and
\IEEEauthorblockN{Anika Islam\textsuperscript{*}}
\IEEEauthorblockA{\textit{Islamic University of Technology}\\
Gazipur, Bangladesh\\
anikaislam@iut-dhaka.edu}
}

\maketitle
{\renewcommand{\thefootnote}{*}\footnotetext{These authors contributed equally to this work.}}

\begin{abstract}
Self-Admitted Technical Debt (SATD) and vulnerabilities often occur in the same
functions, yet detecting both is hard in practice, as running a transformer on every
function is expensive and long functions push their task tags out of the model
input. This paper proposes \sysname (Distilled Vulnerability and SATD
Transformer), a solution that distills a CodeBERTa-small teacher into a three-layer
student built from the layers of the teacher itself. We address the cost of the
teacher using layer selection and per-label temperature-scaled distillation, and
the lost task tags using truncation that keeps the end of long functions. Evaluated
on the NLBSE'27 dataset of 306{,}552 C and C++ functions, our distilled student
reaches average F1 0.930 at 666{,}673 GFLOPs and 60.53s runtime.
It keeps 99.4\% of the teacher's F1 at half its GFLOPs and raises the competition
score from 0.720 for the CodeBERT baseline to 0.901.
\end{abstract}

\begin{IEEEkeywords}
knowledge distillation, self-admitted technical debt, vulnerability detection,
multi-label classification, model efficiency
\end{IEEEkeywords}

\section{Introduction}
Detecting Self-Admitted Technical Debt (SATD) automatically helps teams keep large
code bases maintainable~\cite{potdar2014satd}. Developers mark such debt
with task tags such as \texttt{TODO} and \texttt{FIXME}~\cite{guo2021mat}, and the
code it refers to can contain weaknesses that become exploitable when the debt is
not repaid~\cite{russo2022weaksatd}. Manual review becomes impractical as code bases
scale, motivating the joint detection of both labels in one
model~\cite{RussoEtAl2025VulSATD}.

Recent transformer-based approaches~\cite{feng-etal-2020-codebert,RussoEtAl2025VulSATD}
detect both labels well, yet leave three problems open, namely (1) the computational cost for analyzing every
function at every change, which earlier NLBSE challenges
penalized~\cite{pena2025sbert}, (2) an evaluation that loads every submission as a
RoBERTa classifier, precluding the BERT students of earlier distillation
work~\cite{shah2026tracc,majeed2026kd}, and (3) long functions pushing their task
tags beyond the 512 input tokens, with SATD at only 1.65\% of functions.

This paper presents \sysname, which tackles these problems with (1)~a
three-layer student, \sthree, built from layers 2, 4, and 6 of a CodeBERTa-small
teacher, which keeps 99.4\% of the teacher's F1 at half its GFLOPs,
(2)~per-label temperature-scaled distillation for binary labels, and
(3)~tag-preserving truncation keeping the end of long functions. The source code
and the models are publicly available.\footnote{
Code: \href{https://github.com/nafiurahman00/divast}{https://github.com/naf\/iurahman00/divast}\\
Model: \href{https://huggingface.co/NafiuRahman/divast}{https://huggingface.co/Naf\/iuRahman/divast}}

\section{Related Work}

\textbf{SATD and Vulnerability Detection:} Potdar and
Shihab~\cite{potdar2014satd} introduced SATD through the analysis of code
comments. Guo et al.~\cite{guo2021mat} proposed MAT, which detects SATD from task
tags alone. Russo et al.~\cite{RussoEtAl2025VulSATD} introduced VulSATD, detecting
both labels with one CodeBERT model on MADE-WIC~\cite{MockEtAl2024MadeWIC}.

\textbf{Transformer Models:} CodeBERT~\cite{feng-etal-2020-codebert} pre-trains a
BERT encoder on paired natural language and code. CodeBERTa-small is a six-layer
RoBERTa~\cite{liu2019roberta} model pre-trained on the code of
CodeSearchNet~\cite{husain2019codesearchnet}.

\textbf{Knowledge Distillation:} Hinton et al.~\cite{hinton2015distilling}
trained a small model on the softened outputs of a large one. DistilBERT~\cite{sanh2019distilbert}
initialized its student from every second teacher layer, while
PKD~\cite{sun2019pkd} and TinyBERT~\cite{jiao2020tinybert} also matched hidden
states. At NLBSE'26, TraCC~\cite{shah2026tracc} distilled CodeBERT into TinyBERT
(14.5M parameters), retaining 91\% of teacher F1, and Majeed and
Asim~\cite{majeed2026kd} into MiniLM (22M), retaining 95\%. Both students are
pre-trained BERT models with their own vocabulary, which the NLBSE'27 evaluation
cannot load.

\section{Methodology}
\label{sec:approach}
\begin{figure}[t]
\centering
\includegraphics[width=0.8\columnwidth]{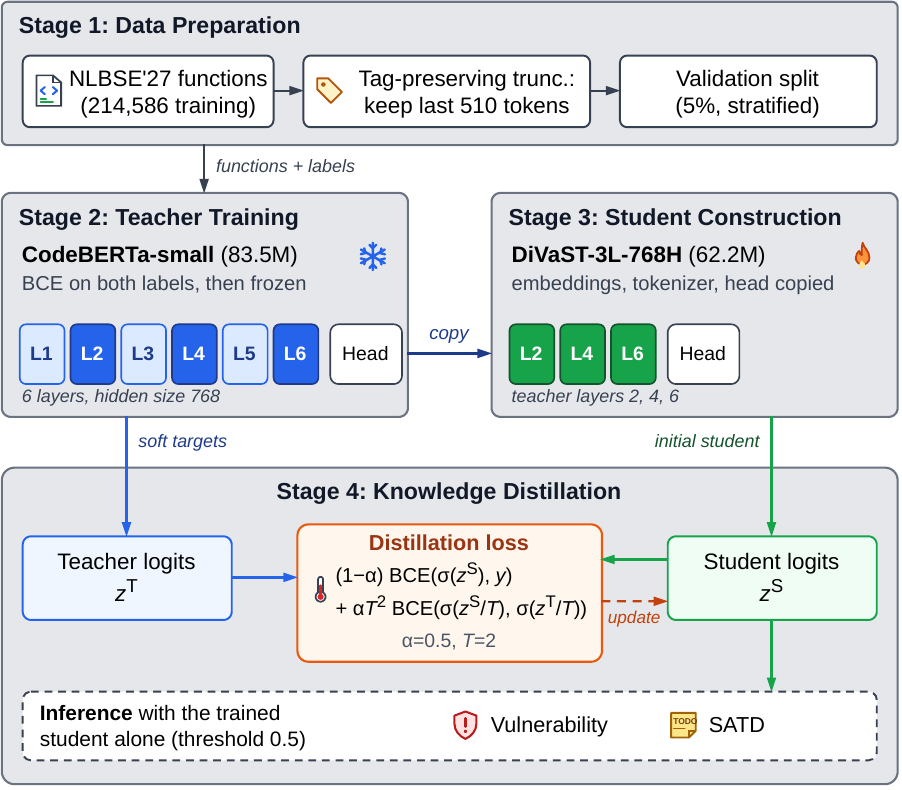}
\caption{Overview of \sysname. The frozen teacher is used twice, as its layers 2, 4, and
6 initialize the student (Stage 3) and its logits give the soft targets of the
distillation (Stage 4). Only the student runs at inference.}
\label{fig:pipeline}
\end{figure}

Fig.~\ref{fig:pipeline} outlines the four stages of \sysname.

\subsection{Dataset}
\label{sec:data}
The NLBSE'27 Tool Competition~\cite{nlbse2027} provides 306{,}552 labeled C and C++
functions with their comments, drawn from MADE-WIC~\cite{MockEtAl2024MadeWIC} and
split into training (214{,}586), public test (30{,}655), and hidden test (61{,}311)
sets. Each sample contains the function text with two binary labels in
[vulnerability, SATD] order, and a label is predicted when its sigmoid exceeds 0.5.

\textbf{Label Imbalance:} Only 1.65\% of training functions are
SATD-positive, against 32.8\% vulnerable. The SATD label
follows MAT~\cite{guo2021mat}, marking a function as positive when one of its comments
contains \texttt{TODO}, \texttt{FIXME}, \texttt{XXX}, or \texttt{HACK}. Still, 61
of the 505 SATD-positive test functions (12\%) contain no such tag in the released
text. The labels overlap, as 66\% of SATD-positive
functions are also vulnerable, motivating joint detection.

\textbf{Validation Split:} We hold out 5\% of the training set (10{,}729
functions), stratified on both labels, for checkpoint and configuration selection.
The public test set remains unchanged for unbiased evaluation.

\subsection{Teacher Training}
\label{sec:teacher}
We fine-tune CodeBERTa-small (83.5M parameters,
huggingface/CodeBERTa-small-v1), a six-layer RoBERTa encoder~\cite{liu2019roberta}
with hidden size 768, whose code-trained tokenizer encodes functions more compactly
than CodeBERT (median 144 vs 175 tokens). Two choices target SATD detection.

\textbf{Tag-Preserving Truncation:} Models detect SATD almost only when a task tag
lies within their input. Rather than keeping the first 510 tokens of a long
function, we keep the last 510, raising the SATD-positive test functions with a
visible tag from 432 to 441 of 505. The truncation side is stored in the tokenizer
configuration, so the evaluation applies it unchanged.

\textbf{Binary Cross-Entropy Loss:} The teacher minimizes the binary cross-entropy
(BCE) of both labels, outperforming class-weighted BCE and focal
loss~\cite{mock2025imbalance} on validation.

\subsection{Student Construction}
\label{sec:student}
We distill the trained teacher into a compact student, \sthree (62.2M parameters),
which keeps the tokenizer, embeddings, hidden size, and classification head of the
teacher, so the evaluation loads it unchanged. We name students by their number of
layers and hidden size, following TinyBERT~\cite{jiao2020tinybert}.

\textbf{Layer Selection:} Following DistilBERT~\cite{sanh2019distilbert}, the
student copies layers 2, 4, and 6 of the teacher. Keeping layer 6 gives the copied
classification head the same kind of input it was trained on. The evaluation pads every
function to 512 tokens, so GFLOPs grow linearly with the number of layers, and
three layers halve them. Parameters decrease only 25\%, as the embedding matrix
holds 40.3M of them and requires no multiplication.

\textbf{Width Reduction:} As an alternative (Section~\ref{sec:config}), a student
keeps all six layers and reduces the hidden size, e.g., to 384 (DiVaST-6L-384H,
31.0M parameters). Weights reading or writing the hidden states are projected onto
the top right singular vectors of the token-embedding matrix of the teacher, and
each layer keeps the heads and feed-forward neurons with the largest weight norms.

\subsection{Knowledge Distillation}
The student is trained on the ground-truth labels and on the probabilities of the
teacher softened by a temperature $T$. As each label is binary, we soften each one
separately instead of applying a softmax across labels, which gives the loss
\begin{equation}
\resizebox{0.9\columnwidth}{!}{$\mathcal{L} = (1-\alpha)\,\mathrm{BCE}\big(\sigma(z^S), y\big)
+ \alpha T^2\,\mathrm{BCE}\big(\sigma(z^S/T), \sigma(z^T/T)\big)$},
\label{eq:kd}
\end{equation}
where $z^S$ and $z^T$ are the student and teacher logits, $y$ the label vector,
$\sigma$ the sigmoid, $\alpha$ the weight of the soft targets, and $T^2$ keeps the
gradients of both terms at the same scale~\cite{hinton2015distilling}. We use
$\alpha$=0.5 and $T$=2, and the teacher stays frozen. A soft target of 0.7, for
example, tells the student that a function looks partly vulnerable, which a
binary label cannot express. As the teacher runs only during
training, any F1 that distillation adds over fine-tuning the three layers directly
comes at no cost in runtime or GFLOPs.

\section{Experimental Setup}
\label{sec:setup}
\textbf{Teacher Selection:} We compared four encoders (CodeBERTa-small,
DistilRoBERTa~\cite{sanh2019distilbert}, CodeBERT, and
GraphCodeBERT~\cite{guo2021graphcodebert}), three losses, and both truncation sides
on validation, and the replication package lists all results.

\textbf{Training Configuration:} The teacher and the layer-selection students
use AdamW with learning rate $3\cdot10^{-5}$, warmed up linearly over the first 6\%
of steps, weight decay 0.01, batch size 32, inputs of 400 tokens, and 3 epochs.
Width-reduction students start further from the teacher and train for 6 epochs at
learning rate $10^{-4}$. We train every configuration of Table~\ref{tab:ablation} with seeds 42, 1, and 2,
and those of Table~\ref{tab:arch} with seed 42.

\textbf{Thresholds:} Tuning the threshold of each label on validation, as
TraCC~\cite{shah2026tracc} and Majeed and Asim~\cite{majeed2026kd} do, changed the
average F1 by at most 0.003, so all models use 0.5.

\textbf{Ablation:} We first remove the teacher entirely, fine-tuning three layers
of the pre-trained CodeBERTa-small on the labels alone (plain fine-tuning). We then remove one
component of \sthree at a time, namely the soft targets ($\alpha$=0), the initialization from the teacher (starting instead from the
pre-trained CodeBERTa-small, like the students of TraCC and Majeed and Asim), the
labels ($\alpha$=1), and the tag-preserving truncation. Finally, we change one setting
at a time, namely the kept layers, $T \in \{1, 4, 8\}$, $\alpha$=0.8, the distillation
loss (logit MSE~\cite{majeed2026kd}), and the training length.
A change joins \sysname only if it raises the mean validation F1 of the three
seeds by more than the standard error of a difference between two three-seed means
(0.0011), and test F1 never guides a choice.

\textbf{Implementation Platform:} We train on an NVIDIA RTX 4090 (24GB) with PyTorch 2.9 and HuggingFace Transformers 5.22, taking under 20 minutes per three-layer student. Runtime and GFLOPs come from the evaluation notebook of the
organizers (batch size 600, half precision, 10 repetitions, PyTorch profiler) on a
Google Colab T4 GPU (16GB), with all models in one session, as runtime
varied by up to 17\% across sessions.

\section{Results}
\label{sec:results}

\subsection{Overall Results}
Table~\ref{tab:main} compares \sthree, which reaches competition score 0.901, with
the baseline and the teacher.

\begin{table}[t]
\centering
\renewcommand{\arraystretch}{0.92}
\caption{F1, Cost, and Score on the Public Test Set}
\label{tab:main}
\footnotesize
\setlength{\tabcolsep}{2.2pt}
\begin{tabular}{lccccccc}
\toprule
& Params & \multicolumn{3}{c}{F1} & Time & & \\
\cmidrule(lr){3-5}
Model & (M) & Vuln & SATD & Avg & (s) & GFLOPs & Score \\
\midrule
CodeBERT & 124.6 & 0.939 & 0.881 & 0.910 & 242.61 & 2{,}666{,}510 & 0.720 \\
CodeBERTa-small & 83.5 & 0.942 & 0.928 & 0.935 & 120.73 & 1{,}333{,}285 & 0.848 \\
\textbf{\sthree} & 62.2 & 0.932 & 0.927 & 0.930 & 60.53 & 666{,}673 & 0.901 \\
\bottomrule
\end{tabular}\\[2pt]
{\footnotesize CodeBERT is the competition baseline, CodeBERTa-small the teacher.}
\end{table}

Against the teacher, \sthree has 25\% fewer parameters and needs half the GFLOPs and
runtime, while keeping 99.4\% of its F1. Against the 12-layer baseline, it trades
0.007 vulnerability F1 for 0.046 SATD F1, so its average F1 is 0.020 higher at 75\%
fewer GFLOPs and runtime.

\subsection{Student Configuration}
\label{sec:config}
\begin{table}[t]
\centering
\renewcommand{\arraystretch}{0.92}
\caption{Effect of the Student Configuration}
\label{tab:arch}
\footnotesize
\setlength{\tabcolsep}{3.2pt}
\begin{tabular}{llcccccc}
\toprule
& & Params & \multicolumn{3}{c}{F1} & & \\
\cmidrule(lr){4-6}
& Model & (M) & Vuln & SATD & Avg & GFLOPs & Score \\
\midrule
& CodeBERTa-small & 83.5 & 0.942 & 0.928 & 0.935 & 1{,}333{,}285 & 0.848 \\
\midrule
\multirow{4}{*}{\rotatebox{90}{Layers}}
& DiVaST-4L-768H & 69.3 & 0.935 & 0.927 & 0.931 & 888{,}877 & 0.883 \\
& \textbf{\sthree} & 62.2 & 0.932 & 0.927 & 0.930 & 666{,}673 & 0.901 \\
& DiVaST-2L-768H & 55.1 & 0.910 & 0.922 & 0.916 & 444{,}469 & 0.912 \\
& DiVaST-1L-768H & 48.0 & 0.802 & 0.912 & 0.857 & 222{,}265 & 0.895 \\
\midrule
\multirow{3}{*}{\rotatebox{90}{Width}}
& DiVaST-6L-512H & 46.1 & 0.847 & 0.920 & 0.884 & 592{,}609 & 0.877 \\
& DiVaST-6L-384H & 31.0 & 0.835 & 0.922 & 0.878 & 333{,}364 & 0.896 \\
& DiVaST-3L-384H & 25.6 & 0.830 & 0.917 & 0.874 & 166{,}692 & 0.908 \\
\bottomrule
\end{tabular}\\[2pt]
{\footnotesize CodeBERTa-small is the teacher. Layers rows keep teacher layers
2, 3, 4, 6 / 2, 4, 6 / 4, 6 / 6, and Width rows reduce the hidden size.}
\end{table}

In Table~\ref{tab:arch}, each removed
layer saves 222{,}204 GFLOPs and 18--24s, worth 0.018--0.020 of score. Score peaks at DiVaST-2L-768H, 0.010 above \sthree, but
it misses 250 more vulnerable functions (+35\%) to save 0.6ms per function. We
submit \sthree, as a missed vulnerability outweighs this runtime saving in
security-critical use. Width reduction cuts GFLOPs by a further 11--75\% but costs
0.046--0.056 F1, almost entirely on vulnerability (0.085--0.102 versus 0.005--0.010
for SATD), for at most 0.007 more score.

\subsection{Ablation Study}
\label{sec:ablation}
\begin{table}[t]
\centering
\caption{Ablation of the Distillation Setup}
\label{tab:ablation}
\footnotesize
\renewcommand{\arraystretch}{0.8}
\setlength{\tabcolsep}{3.5pt}
\begin{tabular}{lcccc}
\toprule
Configuration & Val.\ F1 & $\Delta$ & Test F1 & $\Delta$ \\
\midrule
\textbf{\sthree} & \textbf{0.9149} & -- & \textbf{0.9294} & -- \\
\midrule
Plain fine-tuning (no teacher) & 0.9068 & $-$0.0081 & 0.9230 & $-$0.0064 \\
No soft targets ($\alpha$=0) & 0.9144 & $-$0.0005 & 0.9257 & $-$0.0037 \\
No labels ($\alpha$=1) & 0.9136 & $-$0.0013 & 0.9294 & $-5.4{\times}10^{-6}$ \\
Pre-trained initialization & 0.9095 & $-$0.0054 & 0.9253 & $-$0.0041 \\
Keep first 510 tokens & 0.9109 & $-$0.0040 & 0.9237 & $-$0.0057 \\
\midrule
Layers 1, 3, 5 & 0.9086 & $-$0.0063 & 0.9260 & $-$0.0034 \\
Layers 1, 3, 6 & 0.9083 & $-$0.0066 & 0.9255 & $-$0.0039 \\
\midrule
$T$=1 & 0.9149 & $-7.3{\times}10^{-6}$ & 0.9289 & $-$0.0005 \\
$T$=4 & 0.9144 & $-$0.0004 & 0.9302 & +0.0008 \\
$T$=8 & 0.9136 & $-$0.0013 & 0.9304 & +0.0010 \\
$\alpha$=0.8 & 0.9154 & +0.0005 & 0.9301 & +0.0007 \\
Logit MSE loss & 0.9139 & $-$0.0009 & 0.9306 & +0.0012 \\
\midrule
1 epoch & 0.9098 & $-$0.0051 & 0.9270 & $-$0.0024 \\
2 epochs & 0.9134 & $-$0.0015 & 0.9292 & $-$0.0002 \\
\bottomrule
\end{tabular}\\[2pt]
{\footnotesize Average F1, mean of seeds 42, 1, and 2. \sthree keeps layers 2, 4, 6 with
$T$=2, $\alpha$=0.5, and 3 epochs, and each other row changes one setting. $\Delta$ is the
change versus \sthree. Seed standard deviation is 0.0014 (Val.) and 0.0008 (Test), and
$\Delta$Score = 0.6$\,\Delta$F1.}
\end{table}

In Table~\ref{tab:ablation}, plain fine-tuning of three
pre-trained layers has the runtime and GFLOPs of \sthree but lower F1 in every seed,
and misses 22\% more vulnerable functions (146), with SATD unchanged. Removing three
layers without a teacher thus costs 0.012 F1 versus the teacher, and distillation
recovers 53\% of it at no inference cost. Both uses of the teacher contribute.
Removing the soft targets lowers test F1 in every seed, more on vulnerability
(0.005) than on SATD (0.003), and starting from pre-trained layers costs as much.
Removing the labels lowers validation F1 but not test F1. Keeping layers 1, 3, 5
or 1, 3, 6 costs more on both sets, so evenly spaced layers that include the last
one work best. Keeping the first
510 tokens costs 0.012 SATD F1 on test in every seed, as 10 more SATD functions are
missed. No change of temperature, weight, loss, or training length passes our
selection rule.

\subsection{Error Analysis}
\begin{table}[t]
\centering
\renewcommand{\arraystretch}{0.92}
\caption{Per-Label Error Analysis}
\label{tab:errors}
\footnotesize
\setlength{\tabcolsep}{3.2pt}
\begin{tabular}{lcccccc}
\toprule
& \multicolumn{2}{c}{Vulnerability} & \multicolumn{4}{c}{SATD} \\
\cmidrule(lr){2-3}\cmidrule(lr){4-7}
Model & FP & FN & FP & FN & Tag vis. & Tag det. \\
\midrule
CodeBERT & 571 & 650 & 9 & 100 & 405 & 405 \\
CodeBERTa-small & 514 & 646 & 3 & 65 & 441 & 440 \\
\textbf{\sthree} & 653 & 705 & 5 & 64 & 441 & 440 \\
\bottomrule
\end{tabular}\\[2pt]
{\footnotesize The test set has 10{,}052 vulnerable and 505 SATD functions. Tag vis. counts
SATD functions with a task tag in the input, and Tag det. those detected.}
\end{table}

As Table~\ref{tab:errors} shows, \sthree detects 99.8\% of the
SATD-positive functions whose task tag lies within its input, and 60 of its 64 missed
functions contain no tag at all, so its SATD recall reaches the ceiling set by tag
visibility. The compact tokenizer and tag-preserving truncation make 36 more tags
visible than the baseline input, removing 36 of its 100 misses. For vulnerability, compression adds 139
false alarms and 59 misses versus the teacher. Distillation removes 15\% of the
vulnerability errors of plain fine-tuning. The misses and false alarms of \sthree differ by only 8\%, consistent with the small effect of threshold tuning.

\subsection{Competition Score}
The NLBSE'27 Tool Competition ranks systems by a score that weights average F1 by
0.6, and runtime and GFLOPs by 0.2 each,
\begin{equation}
\resizebox{0.86\columnwidth}{!}{$\textit{Score} = 0.6\,\textit{avg\_F1}
+ 0.2\max\!\big(\tfrac{1000 - r}{1000}, 0\big)
+ 0.2\max\!\big(\tfrac{3{,}000{,}000 - g}{3{,}000{,}000}, 0\big)$},
\label{eq:score}
\end{equation}
where $r$ is the runtime in seconds of one pass over the test set and $g$ its
GFLOPs. The evaluation pads all functions to 512 tokens, so $r$ and $g$ depend only
on the number of layers and their width. Of the +0.182 score gain of \sthree over the
baseline, GFLOPs contribute 0.133, F1 0.012, and runtime 0.036, demonstrating
that computation dominates the score.

\section{Discussion}
Distillation shrinks CodeBERTa-small by 25\% in parameters and 50\% in GFLOPs and
runtime at 99.4\% of its F1,
against 91\% and 95\% for the pre-trained students of
NLBSE'26~\cite{shah2026tracc,majeed2026kd}, as our student shares the tokenizer,
embeddings, and head of its teacher. The teacher matters most for vulnerability, as
plain fine-tuning loses 0.012 vulnerability F1 but almost no SATD F1, suggesting
that distillation transfers code semantics that task tags do not reveal. SATD survives every compression, losing at
most 0.010 F1, as it depends on whether a task tag is visible. Vulnerability
detection instead requires the full hidden size, suggesting that width reduction
loses the code semantics of the teacher. In practice, \sthree classifies about 500
functions per second on a T4, fast enough to check every changed function at each
commit.

\textbf{Threats to Validity:} We report the public test set, as the labels of the
hidden test set (61{,}311 functions) are not released. The SATD label reflects task
tags~\cite{guo2021mat}, so high SATD F1 mainly shows that the tags are found. Ablation
differences below the seed standard deviation are within training noise. T4 runtime varies by up to 17\% across sessions, so all models
share one session.

\section{Conclusion}
\label{sec:conclusion}
We presented \sysname, which compresses a fine-tuned CodeBERTa-small into a
three-layer student made of the teacher's own layers and trains it with per-label
temperature-scaled distillation to detect vulnerabilities and SATD together. On the
306{,}552 C and C++ functions of NLBSE'27, the student reaches average F1 0.930 at
666{,}673 GFLOPs and 60.53s, for a competition score of 0.901. Distilling into the teacher's own layers keeps
99.4\% of its F1 at half the GFLOPs and recovers half of the F1 that plain
fine-tuning loses. Width reduction instead trades up to 0.056 F1 for at most
0.007 score, almost entirely on vulnerability, and keeping the end of long functions
makes 9 more task tags visible, bringing SATD recall to the ceiling set by tag
visibility. Future work includes quantization and students that reduce both depth
and width.

\renewcommand{\IEEEbibitemsep}{0pt plus 0.5pt}
\bibliographystyle{IEEEtran}
\bibliography{references}

\end{document}